\documentclass[letterpaper,twocolumn,10pt]{article}
\usepackage{usenix2019_v3}

\usepackage{tikz}
\usepackage{amsmath,amsthm}
\theoremstyle{definition}
\newtheorem{numbereddefinition}{Definition}
\usepackage[normalem]{ulem}
\usepackage{endnotes,microtype,xspace,fancyvrb,multirow}
\usepackage{xspace}
\usepackage{pifont}
\usepackage{anyfontsize}
\usepackage{booktabs}
\usepackage{graphicx}
\usepackage{fp}
\usepackage{caption}

\usepackage[most]{tcolorbox}
\tcbset{
  mybox/.style={
    colback=white,
    colframe=black,
	boxrule=0.5pt,
    top=1mm, bottom=1mm,
	before skip=10pt,
    after skip=15pt,
  }
}

\newenvironment{definition}[1][]{\par\noindent\begin{minipage}{\columnwidth}
  \begin{numbereddefinition}[#1]\leavevmode
  \begin{tcolorbox}[mybox, left=2mm, right=2mm, top=0.8mm, bottom=0.8mm,
    before skip=2pt, after skip=2pt]
  \small\setlength{\abovedisplayskip}{3pt}\setlength{\belowdisplayskip}{3pt}}{\end{tcolorbox}
  \end{numbereddefinition}
  \end{minipage}\par
}

\usepackage{listings}
\usepackage{textcomp}
\usepackage{stmaryrd}
\usepackage{enumitem}
\usepackage{array}
\usepackage{wrapfig}
\usepackage{makecell}
\usepackage{subcaption}
\usepackage{titlesec}
\usepackage{tabularx}
\usepackage{fontenc}
\usepackage{bbding}
\usepackage{url}
\usepackage{colortbl}
\usepackage{layout}
\usepackage{multicol}
\usepackage{longtable}

\usepackage{xcolor}
\usepackage{hyperref}
\hypersetup{
    colorlinks=true,
    linkcolor=blue!50!black,
    citecolor=violet!70!black,
    urlcolor=cyan!30!black
}
\hypersetup{
  pdftitle={vHarness: Formally Verifying AI Agent Harnesses via a Microkernel Architecture},
  pdfauthor={Hengbin Zhang, Dong Du, Erhu Feng, Ming Fu, Yubin Xia, Haibo Chen},
}
\usepackage{cleveref}
\usepackage{pbalance}
\makeatletter
\patchcmd{\@PBmanageBalancingPasses}
  {\toggletrue{@PBimpossible}}
  {\providetoggle{@PBpg\@Roman{\@PBprevLastPage}alreadyBalanced}\iftoggle{@PBpg\@Roman{\@PBprevLastPage}alreadyBalanced}{\global\togglefalse{@PBstabilized}\@PBsaveUnbalancedInfo[update]\@PBnotifyRerun}{\toggletrue{@PBimpossible}}}
  {}{}
\makeatother

\RequirePackage[T1]{fontenc}
\RequirePackage[tt=false, type1=true]{libertine}
\RequirePackage[varqu]{zi4}
\RequirePackage[libertine]{newtxmath}

\usepackage{xparse}

\DeclareMathAlphabet{\mathpzc}{OT1}{pzc}{m}{it}
\RequirePackage[mathcal]{euscript}
\RequirePackage{bbold}

\DeclareRobustCommand{\sys}{\texorpdfstring{vHarness}{vHarness}\xspace}
\DeclareRobustCommand{\veripi}{\texorpdfstring{veriPi}{veriPi}\xspace}
\DeclareRobustCommand{\veridsh}{\texorpdfstring{veriDSH}{veriDSH}\xspace}

\newcommand{\vhExecSloc}{14{,}320}

\newcommand{\vhKernelSpecProofSloc}{21{,}875}

\newcommand{\vhTrustedSloc}{72}

\newcommand{\vhSpecProofRatio}{1.53\times}

\newcommand{\vhVeripiReuse}{66.4\%}
\newcommand{\vhVeridshReuse}{50.7\%}
\newcommand{\vhVerifChecks}{1{,}989}
\newcommand{\vhRuntimeChecks}{1{,}945}
\newcommand{\vhInternalChecks}{1{,}061}
\newcommand{\vhEteChecks}{44}
\newcommand{\vhEteTheorems}{27}

\newcommand{\vhEteTotalSloc}{2{,}391}

\newcommand{\vhRuntimePostcondCov}{884/884}
\newcommand{\vhPostcondCov}{886/886}

\newcommand{\vhAllVerifTime}{348.6\text{ s}}

\newcommand{\vhHostRules}{13}
\newcommand{\vhHostShimSloc}{17{,}315}
\newcommand{\vhHostShimShare}{3.2\%}
\newcommand{\vhHostShimFiles}{86}

\newcommand{\vhHostAnalyzerMs}{151\text{ ms}}

\newcommand{\myparagraph}[1]{\vspace {2.5pt}\noindent\emph{\textbf{#1}}}

\begin{document}

\date{}

\title{\Large \bf \sys: Formally Verifying AI Agent Harnesses \\via a Microkernel Architecture}

\hypersetup{pdfauthor={Hengbin Zhang, Dong Du, Erhu Feng, Ming Fu, Yubin Xia, Haibo Chen}}
\makeatletter
\patchcmd{\@maketitle}{\vbox to 1.0in}{\vbox to 1.88in}{}{}
\patchcmd{\@maketitle}{\vskip 0.375in minus 0.300in}{\vskip 0.16in}{}{}
\makeatother
\author{{\rm Hengbin Zhang$^{1,2}$,\; Dong Du$^{\textrm{\fontsize{6.5pt}{7pt}\selectfont\Envelope}\,1,2}$,\; Erhu Feng$^{1,2}$,\; Ming Fu$^{3}$,\; Yubin Xia$^{1,2}$,\; Haibo Chen$^{1,2}$}\\[3pt]
{\normalsize\rm $^1$Institute of Parallel and Distributed Systems, Shanghai Jiao Tong University}\\
{\normalsize\rm $^2$Engineering Research Center for Domain-specific Operating Systems, Ministry of Education, China}\\
{\normalsize\rm $^3$Fields Lab, Huawei}}

\maketitle

\begingroup
\NoHyper
\renewcommand*{\thefootnote}{\textrm{\fontsize{6.5pt}{7pt}\selectfont\Envelope}}
\footnotetext[1]{Corresponding author: Dong Du (\href{mailto:dd_nirvana@sjtu.edu.cn}{\nolinkurl{dd_nirvana@sjtu.edu.cn}}).}
\endNoHyper
\endgroup
\setcounter{footnote}{0}

\begin{abstract}
Agent harnesses control what large language models (LLMs) see and what they can do on a user's machine.
Bugs in a harness can silently corrupt agent reasoning and local execution.
E.g., mis-paired tool results can cause repeated work that burns tokens without progress, while unrevoked tool calls can modify files after user cancellation.
Preventing these failures requires \emph{async safety}, a new correctness property we define for agent harnesses.
However, achieving async safety is as error-prone as concurrent programming: events can mutate shared control state while a handler waits on I/O.
Existing harnesses such as Pi and DeepSeek Harness have repeatedly fixed bugs that violate async safety.

We observe that while harness ecosystems (e.g., UIs and plugins) are massive and evolve rapidly,
\emph{the stateful core governing async safety is compact and stable},
motivating a microkernel-like split between unverified \emph{harness services} and a formally verified \emph{harness kernel}.
We present \sys, which isolates the control logic governing async safety in a small, verified per-session kernel while host services perform I/O asynchronously.
To prove async safety in Verus, we use a three-layer verification architecture that establishes \emph{interrupt-safe causal refinement} for each run-to-completion kernel call, uses induction over call sequences to prove safety across asynchronous interruptions, and composes the kernel with a model of the asynchronous host.
Under these rules, the composition proof extends kernel guarantees to external effects such as tool launches.
We apply \sys to Pi and DeepSeek Harness to build \veripi and \veridsh.
Across both integrations, all $17{,}719$ upstream tests pass and all $63$ evaluated failure scenarios are blocked.
\sys prevents $440$ of $846$ ($52.0\%$) historical bugs in Pi and DSH,
and
adds only ${\sim}1\text{ ms}$ of turn latency ($<0.5\%$ end-to-end overhead).

\end{abstract}

\section{Introduction}
\label{sec:intro}

\begin{figure}[!t]
\centering
\includegraphics[width=\columnwidth]{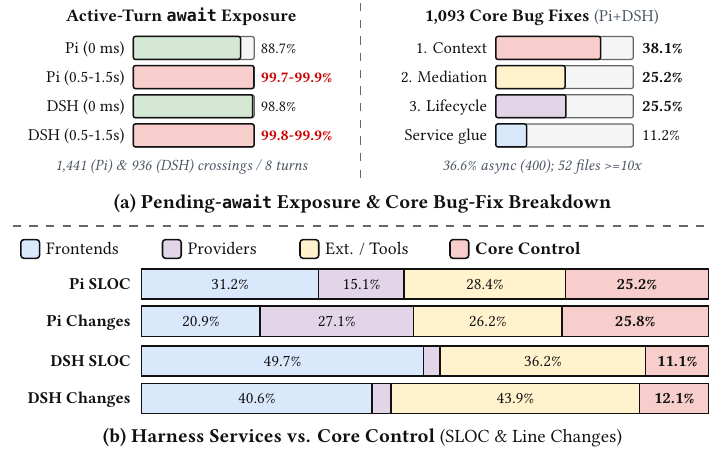}
\vspace{-1.2em}
\caption{\textbf{Characterization of Pi and DSH.} \emph{(a)~Fraction of active turn time spent waiting at \textup{\texttt{await}} points (left) and core fixes by class (right). Async events triggered $400$ of $1{,}093$ fixes ($36.6\%$). (b)~SLOC and line changes across $22{,}346$ commits. The narrow DSH provider segments account for about $3.0\%$ of SLOC and $3.4\%$ of changes.}}
\vspace{-0.8em}
\label{fig:motiv-study}
\end{figure}

An \emph{agent harness} (e.g., Claude~\cite{claudecode,claudeweb}, Codex~\cite{codex}, Pi~\cite{PiAgent}, and DSH~\cite{deepseek-harness2026}) serves as the OS for AI agents~\cite{mei2025aios,packer2024memgptllmsoperatingsystems,3737916.3739517,Wang2024OpenHandsAO,chen2025aiopslabholisticframeworkevaluate},
controlling both the history an LLM reasons from and the actions it executes on a user's machine.
Unlike fail-stop crashes, state bugs in a harness silently corrupt autonomous workflows.
E.g., dropping or mis-pairing a tool result (as in Pi~\cite{pi-bug-b9cd557,pi-bug-240eb29}) can cause an agent to repeat completed work and burn tokens without progress,
or break the session with API pairing errors~\cite{anthropic-tool-use, openai-function-calling}.
Worse, if an in-flight operation retains stale authority after cancellation or policy edits (as in DSH~\cite{dsh-bug-a9f7ea7}), it can read sensitive files or overwrite workspace data after the user revokes access.

Preventing these hazards requires a foundational correctness guarantee that we term \textbf{async safety}: across asynchronous events (e.g., cancellations, callbacks, reloads, and crashes), a harness must enforce
(1)~\emph{causal prompt integrity}, pairing every tool call uniquely with its result or cancellation marker;
(2)~\emph{mediated tool execution}, running OS tools only for live turns with approved arguments and budgets; and
(3)~\emph{quiescent plugin lifecycles}, keeping providers live for active dependents and draining cleanups before reload disposal.
However, enforcing async safety is challenging because agent turns spend nearly their entire execution waiting on external I/O (such as LLM streams, plugin hooks, and OS subprocesses).
In Pi and DSH, active turns spend over $99\%$ of their time suspended at \texttt{await} points ($88.7\%$--$98.8\%$ even with zero LLM latency; Figure~\ref{fig:motiv-study}a, left; \S\ref{sec:motivation}), leaving shared control state continually exposed to arriving cancellations and steering inputs.
Consequently, in Pi and DSH,
$88.8\%$ of all $1{,}093$ core bug fixes fall into these three classes and recur in the same hotspot files (Figure~\ref{fig:motiv-study}a, right), showing that ad-hoc patches cannot secure asynchronous state.

Eliminating such races systematically calls for \emph{formal verification}~\cite{sel4,3026877.3026928,cortenmm,verismo,FormalBPFJit};
however, verifying monolithic harnesses in place is intractable: UI, provider, and plugin code dominates the codebase ($75\%$--$89\%$ of SLOC; Figure~\ref{fig:motiv-study}b),
whereas the stateful core governing async safety is compact and stable.
Motivated by the \textbf{\emph{microkernel principle}}~\cite{10.1145/224056.224075,254384,298715}, we decouple unverified \textbf{harness services} from a formally verified \textbf{harness kernel}, providing three benefits:
(1)~\emph{state isolation and complete mediation}, preventing service bugs from corrupting prompts or bypassing tool checks;
(2)~\emph{tractable verification} of the compact kernel without rewriting surrounding ecosystems; and
(3)~\emph{cross-harness reuse} via a shared core and thin extensions.

Building \sys on this architecture raises three challenges:

\myparagraph{Challenge 1: How to mediate multi-step workflows across non-blocking calls?}
In an agent harness, authorizing a tool call is a multi-step workflow interleaved with asynchronous I/O (e.g., running plugin hooks that inspect or rewrite arguments before OS launch).
To keep the verified kernel free of reentrant I/O callbacks, external I/O runs in unverified services while kernel calls execute non-blockingly to completion, splitting each workflow across separate calls.
Yet tracking progress or passing large payloads (e.g., transcripts, schemas, and file edits) across calls either exposes control state and approved arguments to service races, or incurs high copy and verification overhead~\cite{verus,cortenmm,anvil}.

\myparagraph{Challenge 2: How to handle and verify mid-turn interrupts without turn-level atomicity?}
When an interrupt (such as \texttt{Ctrl-C} cancellation) arrives while tools are running,
the harness can neither roll back external OS effects~\cite{fscq,yggdrasil,VINO} nor wait on exiting subprocesses,
yet must immediately restore a paired prompt and drop late callbacks.
Moreover, deductive verifiers~\cite{verus,cortenmm,anvil,reffs} check single non-blocking calls rather than multi-call turns interleaved with concurrent host I/O and crashes,
leaving a gap between single-call invariants and end-to-end async safety.

\myparagraph{Challenge 3: How to customize heterogeneous harnesses without duplicating proofs?}
Harnesses enforce divergent turn rules and plugin models (\S\ref{sec:bg-arch}), from Pi's centralized priority queues and flat hooks to DSH's peer-plugin dependency graph with live hot-reload and nested workers.
Leaving them in unverified services re-exposes state to races, whereas building separate kernels duplicates code and proofs.

\sys addresses these challenges with three techniques.
First, \sys isolates critical state in private kernel tables behind generation-checked descriptors across four OS-inspired abstractions (\texttt{AgentTask}, \texttt{ContextSpace}, \texttt{ActionCap}, and \texttt{ExtensionDomain}).
Each call runs atomically and returns the next I/O action, tracking asynchronous hooks via private continuation slots before issuing a single-use \texttt{ActionCap} bound to the approved argument bytes.
Keeping raw text and heuristic search in services while validating message IDs, flat schema tables, and byte-slice edits in-kernel avoids copy and proof blowup.

Second, \sys decouples immediate logical revocation from asynchronous cleanup and proves end-to-end safety
via a \textbf{three-layer verification architecture} in Verus.
At the base, \emph{interrupt-safe causal refinement} (\S\ref{sec:verif-model}) bridges multi-call turns and single-call verification by splitting kernel state into \emph{committed state} (paired history, settled quotas, and active plugins), where all safety invariants hold after every call,
and epoch-tagged \emph{in-flight state} staging active tool batches, hooks, and steering inputs separately.
Intermediate calls mutate only in-flight state and commit atomically once a batch settles,
whereas cancellation or crash recovery increments the task's monotonic \texttt{epoch} to pair unfinished calls with cancellation markers and reduce prior-epoch callbacks to no-ops.
Above this base, \emph{multi-step trace induction} (\S\ref{sec:verif-traces}) lifts invariants across arbitrary call sequences,
and \emph{compositional host verification} (\S\ref{sec:verif-e2e}) couples the kernel with host I/O and storage under checked adapter rules.

Third, \sys adopts a \textbf{split-kernel design} pairing a shared \emph{common \sys} core with thin \emph{verified harness-specific kernels}.
Common \sys captures local turn rules (e.g., aborted-stream handling and post-hook schema re-checks) as typed policy modes under one proof,
while delegating plugin lifecycles behind \texttt{ExtensionDomain} to support \veripi's versioned hook swaps and \veridsh's acyclic dependency graph with staged hot-reload.

We implement \sys in Rust and Verus~\cite{verus} ($\vhExecSloc$ verified executable SLOC with zero admitted axioms), compile it to in-process WebAssembly~\cite{10.1145/3062341.3062363}, and integrate it into Pi and DSH via thin host shims (${\sim}\vhHostShimShare$ of combined SLOC) checked by static analysis to build \veripi and \veridsh, reusing over $50\%$ of verified kernel code (\S\ref{sec:impl}).
Evaluations (\S\ref{sec:eval}) show that \veripi and \veridsh pass all $17{,}719$ upstream tests, block all $63$ evaluated failure scenarios (retrospective coverage: $440/846$ historical stateful fixes), and add ${\sim}1\text{ ms}$ of median turn latency ($<0.5\%$ end-to-end overhead).
The source code of \sys and \veridsh will be released when the paper is published, and we will also consider releasing an extended version with additional technical details if necessary.

\begin{figure*}[t]
\centering
\includegraphics[width=0.98\textwidth]{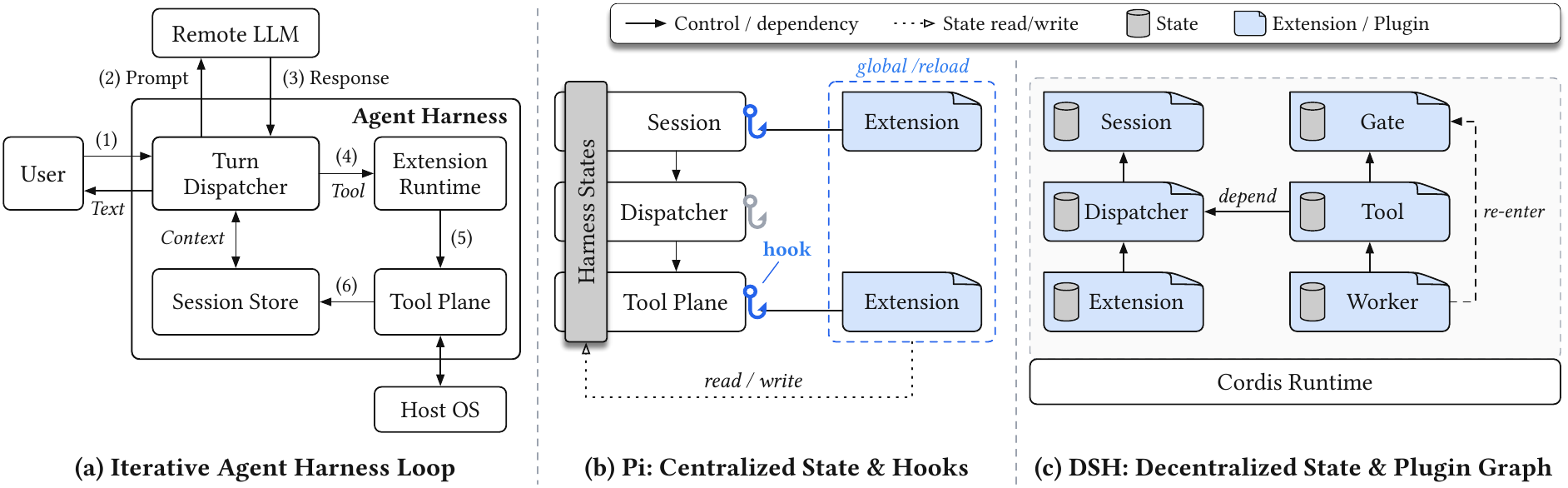}
\vspace{-0.4em}
\caption{\textbf{Architecture of agent harnesses.} \emph{(a)~Iterative turn loop across four subsystems; (b)~Pi's centralized shared state with peripheral hook extensions; (c)~DSH's decentralized per-plugin states wired as a peer dependency graph atop the Cordis runtime.}}
\vspace{-0.4em}
\label{fig:harness-arch}
\end{figure*}

\section{Agent Harness and Failures}
\label{sec:motivation}

\subsection{Architecture of Agent Harnesses}
\label{sec:bg-arch}

An agent harness mediates between users, LLMs, and the local OS via an iterative loop~\cite{yao2023reactsynergizingreasoningacting,3737916.3739517} across four subsystems (Figure~\ref{fig:harness-arch}a).
Upon user input, the \emph{Turn Dispatcher} queries the \emph{Session Store} (history, branch forks, and compaction) to project the active LLM prompt and reassembles streamed responses.
Final text returns to the user, whereas proposed tool calls pass through the \emph{Extension Runtime} (plugin tools and hooks) into the \emph{Tool Plane} (schema/path checks and OS file or shell execution) before recording results in the Session Store.
Mainstream harnesses~\cite{claudecode,claudeweb,codex} implement these subsystems in JavaScript/TypeScript for ecosystem reach, yet organize state and extensibility in two contrasting ways:

\myparagraph{Pi: Centralized State with Hook Extensions (Figure~\ref{fig:harness-arch}b).}
Pi~\cite{PiAgent} centralizes state inside a fixed controller (\texttt{AgentSession}) where history, turn queues, and built-in tools share one mutable state block; extensions attach as peripheral callbacks that read or mutate shared state across \texttt{await} points and hot-swap via \texttt{/reload}.

\myparagraph{DSH: Decentralized State with a Peer-Plugin Graph (Figure~\ref{fig:harness-arch}c).}
DeepSeek Harness (DSH)~\cite{deepseek-harness2026} eliminates any fixed core: every subsystem is an independent plugin owning local state atop \textbf{Cordis}~\cite{shi2026programmingparadigmspatiotemporalcomposability}.
Plugins form a directed dependency graph with chained hooks; hot-reloading a provider must deactivate dependents first and unwind cleanups in reverse order, while subagent and scripted workers issue nested tool calls back through the graph (\S\ref{sec:impl-veridsh}).

\emph{Across both centralized and decentralized designs, agent harnesses share the same four control subsystems yet manage critical control state directly inside asynchronous runtime code without isolation or formal guarantees \textbf{(Finding 1)}.}

\subsection{Failures Caused by State Contention}
\label{sec:bug-classes}

\begin{figure*}[!t]
\centering
\includegraphics[width=0.98\textwidth]{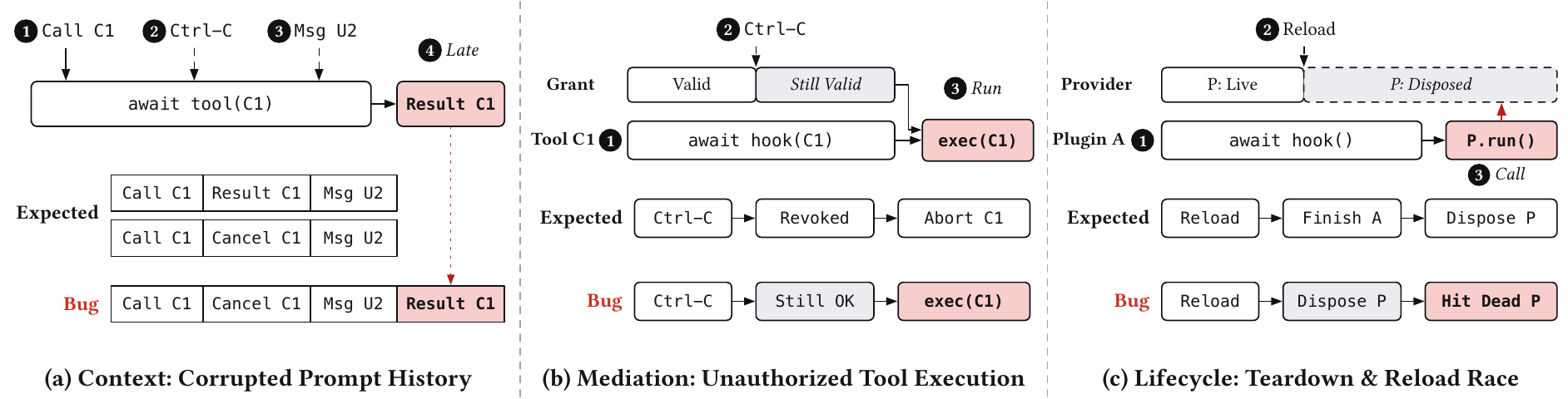}
\vspace{-0.4em}
\caption{\textbf{Three classes of async-safety failures under concurrent event interleavings.} \emph{Each fig contrasts the expected behavior against a buggy interleaving across a suspended \textup{\texttt{await}} operation: (a)~corrupted prompt history when a late tool callback appends \textup{\texttt{Result C1}} after cancellation and a new user prompt; (b)~unauthorized tool execution when turn cancellation fails to revoke an approved grant before OS dispatch; (c)~teardown and hot-reload race when a live reload disposes a provider while a dependent plugin is still waiting.}}
\vspace{-0.4em}
\label{fig:motiv-failures}
\end{figure*}

\myparagraph{Concurrent Async Events Over Shared Mutable State.}
Even on a single OS thread, yielding at \texttt{await} in JS/TS
splits turn handlers into non-atomic fragments while leaving partially updated state exposed on the shared heap to arriving \texttt{Ctrl-C} cancellations, steering inputs, hot-reloads, and finishing tool callbacks
(similar issues arise in Python or Rust \texttt{async/await}~\cite{10.1145/3133910}).
Across core control modules, Pi and DSH contain $229$ and $150$ \texttt{await} sites sharing dozens of mutable fields with interrupt handlers, yielding ${\sim}100$--$180$ times per active turn in persistent multi-tool sessions.
As shown in Figure~\ref{fig:motiv-study}a (left),
even at $0\text{ ms}$ LLM delay, unfinished turn state sits exposed across pending I/O waits for $88.7\%$--$98.8\%$ of turn time, rising to $99.7\%$--$99.9\%$ under $0.5$--$1.5\text{ s}$ LLM delays.
\emph{Agent turns split execution across hundreds of non-atomic I/O waits and spend nearly their entire lifetime with shared control state exposed to concurrent events \textbf{(Finding 2)}.}

Trustworthy operation under such contention requires \textbf{async safety}: across arbitrary interrupts, callbacks, hot-reloads, and crashes, a harness must (1)~keep prompt and crash histories causally paired, (2)~dispatch only live, authorized tool calls, and (3)~transition plugin lifecycles without breaking active dependents or cleanups.
Existing harnesses violate all three requirements across \texttt{await} points (Figure~\ref{fig:motiv-failures}):

\myparagraph{\underline{Failure-1: Context.} Corrupted Prompt and Crash States.}
LLM APIs require every \texttt{ToolCall} to pair uniquely with a \texttt{ToolResult} (or cancellation record) before the next user turn~\cite{anthropic-tool-use, openai-function-calling}.
Yet if a turn yields at \texttt{await tool(C1)} and the user presses \texttt{Ctrl-C} before sending \texttt{Msg U2}, a late callback from the exiting OS subprocess can still append \texttt{Result C1} past \texttt{Msg U2} (Figure~\ref{fig:motiv-failures}a); mid-turn steering, branch switches, and pre-\texttt{fsync} crashes likewise orphan entries and break sessions with \texttt{HTTP 400} errors.

\myparagraph{\underline{Failure-2: Mediation.} Unauthorized Tool Execution.}
Safe OS dispatch requires verifying live turn status, schema/path rules, and hook-approved arguments atomically before execution.
Instead, when \texttt{C1} passes initial checks and yields at \texttt{await hook(C1)}, an intervening \texttt{Ctrl-C} cancels the turn without revoking the local grant, letting the resumed handler invoke \texttt{exec(C1)} anyway (Figure~\ref{fig:motiv-failures}b); truncated JSON, hook-rewritten arguments, and drifted edit spans similarly slip past initial checks.

\myparagraph{\underline{Failure-3: Lifecycle.} Plugin Teardown and Hot-Reload Races.}
Dynamic plugins require providers to stay live while dependents run and cleanups to finish before replacement.
Yet if \texttt{Plugin A} yields in \texttt{await hook()} while a live reload disposes \texttt{Provider P} early, \texttt{Plugin A} resumes into a disposed provider or leaks cleanups (Figure~\ref{fig:motiv-failures}c); even Cordis's formal calculus~\cite{shi2026programmingparadigmspatiotemporalcomposability} suffered reentrant publication and reload races in its shared-heap TypeScript runtime.

\myparagraph{Prevalence and Recurrence in Real-World Commits.}
To understand how often these failures arise in practice, we audit all $22{,}346$ non-merge commits in Pi and DSH and identify $1{,}093$ core bug fixes ($450$ in Pi and $643$ in DSH; Figure~\ref{fig:motiv-study}a, right), $88.8\%$ ($971/1{,}093$) of which fall into the three failure classes above.
Excluding $247$ fixes to stateless UI, configuration, and transport code mixed into core files leaves $846$ stateful control and mediation fixes ($99.4\%$ in these three classes).
Moreover, bugs recur repeatedly in the same core files ($52$ files required $\ge 10$ fixes each): because shared state is updated across many asynchronous paths, patching one race often leaves another path able to violate the same invariant (e.g., fixing user steering in Pi's tool loop still let extension callbacks insert messages between a tool call and its result).
\emph{Async-safety bugs recur pervasively across core files because ad-hoc local fixes cannot enforce global state invariants across concurrent asynchronous events \textbf{(Finding 3)}.}

\subsection{The Gap to a Formal Harness}
\label{sec:why-hard}

Guaranteeing async safety systematically calls for formal verification, yet monolithic harnesses can neither be rewritten ($545\text{K}$ SLOC of TS) nor verified in place by verifiers such as Verus~\cite{verus,cortenmm,anvil}.
Fortunately, verifying the entire codebase is unnecessary (Figure~\ref{fig:motiv-study}b): surrounding harness services drive $74.8\%$--$88.9\%$ of SLOC and $74.2\%$--$87.9\%$ of code changes, whereas core control packages occupy only $40.1\text{K}$--$42.7\text{K}$ SLOC.
Even within those $40.1\text{K}$--$42.7\text{K}$-SLOC core packages, much of the code handles stateless prompt formatting, configuration loaders, legacy log-format adapters, and OS child-process glue.
Separating the stateful core alone yields a ${\sim}14\text{K}$-SLOC kernel while leaving stateless and OS-facing plumbing in unverified services (\S\ref{sec:impl}).
\emph{While harness services are massive and evolve rapidly, the stateful control and mediation core is compact and structurally shared across harnesses \textbf{(Finding 4)}, motivating an isolated, formally verified harness kernel~\cite{sel4,FormalBPFJit} (\S\ref{sec:overview}).}

\section{Design Overview}
\label{sec:overview}

\begin{figure}[!t]
\centering
\includegraphics[width=\columnwidth]{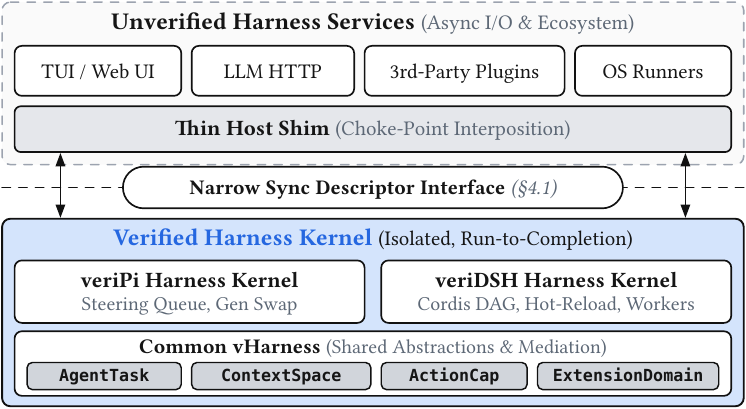}
\vspace{-1.2em}
\caption{\textbf{Architecture of \sys.} \emph{Unverified harness services interact with the verified harness kernel across a narrow interface.}}
\vspace{-0.6em}
\label{fig:overview}
\end{figure}

Existing agent harnesses violate async safety because they entangle fast-changing service code (e.g., UIs) with critical state on one shared asynchronous heap.
Motivated by Finding~4, \sys isolates all safety-critical state and mediation inside a formally verified \emph{harness kernel} executing non-blocking transitions, while leaving ecosystems untouched as unverified \emph{harness services} (Figure~\ref{fig:overview}).

\subsection{$\mu$kernel-based Harness Architecture}
\label{sec:ov-arch}

Just as a microkernel separates system services from a privileged kernel~\cite{10.1145/224056.224075,sel4}, \sys places all I/O-intensive and rapidly evolving components in unverified \emph{harness services}, including terminal and UIs, LLM network clients, third-party plugin code, and OS subprocess runners.
Crucially, harness services no longer hold or mutate safety-critical control state: they cannot directly edit active prompt histories, self-approve tool execution, deduct resource budgets, or swap live plugin registries.
Instead, all critical state resides inside private kernel memory, and a thin adapter layer (which we call the \emph{host shim}) interposes on external I/O boundaries to route control decisions through the kernel.

Inside the kernel boundary, \sys adopts a \emph{split-kernel} design so one verified foundation supports diverse harnesses without duplicating proofs.
Production harnesses such as Pi~\cite{PiAgent} and DSH~\cite{deepseek-harness2026} share the same core async-safety properties\footnote{Closed-source harnesses such as Codex~\cite{codex} and Claude Code~\cite{claudecode,claudeweb} are out of scope because their source code is unavailable, though their public documentation indicates these foundational invariants apply as well (\S\ref{sec:related}).}, yet customize session interaction and plugin management differently (\S\ref{sec:bg-arch}).
Accordingly, the verified kernel splits into:
(1)~\textbf{common \sys}, a harness-agnostic core implementing task scheduling, session history and prompt views, tool mediation, and crash journaling; and
(2)~a thin \textbf{verified harness-specific kernel} capturing custom policies such as Pi's priority input queues and hook swaps (\veripi) or DSH's Cordis dependency graph, staged hot-reload, and nested scripted workers (\veridsh).
Common \sys can serve standalone for new harnesses or pair with a harness-specific kernel for drop-in integration.

\myparagraph{Assumptions and Scope.}
\sys targets \emph{asynchronous control-plane correctness} across buggy or racing harness services, user interrupts, malformed LLM streams, and process crashes, assuming each session runs on a single event-loop thread (standard in harnesses).
Confining malicious plugins or subprocesses that issue direct OS syscalls is orthogonal and handled by existing OS sandboxes (\S\ref{sec:related}).

\subsection{Abstractions of \sys}
\label{sec:ov-abs}

Following the microkernel principle of minimality~\cite{10.1145/224056.224075,sel4}, \sys captures all safety-critical state using four orthogonal, OS-inspired abstractions (Figure~\ref{fig:overview}):
\begin{itemize}[leftmargin=3mm, nosep, topsep=3pt]
\item \textbf{\texttt{AgentTask} (OS process):} Tracks an active run or child subagent, maintaining its phase, hierarchical turn/token/cost quotas, and a monotonic \emph{epoch} counter whose $O(1)$ increment invalidates stale in-flight work upon cancellation, branch switch, or crash recovery.
\item \textbf{\texttt{ContextSpace} (address space):} Separates append-only session history from an active \emph{prompt view}~\cite{packer2024memgptllmsoperatingsystems} (analogous to physical memory vs.\ a page table), remapping branch forks and compactions without overwriting history while enforcing call--result pairing.
\item \textbf{\texttt{ActionCap} (OS capability / file descriptor):} Serves as a single-use, unforgeable token required to invoke any OS tool, issued after schema, path, and hook checks to bind the approved argument bytes to the live task epoch.
\item \textbf{\texttt{ExtensionDomain} (kernel module):} Tracks dynamic plugin lifecycles, hooks, cleanup handlers, and service dependencies so providers stay live while dependents run and hot-reloads switch cleanly.
\end{itemize}

\myparagraph{Putting It All Together.}
Across an agent turn, \textbf{(1)}~the host shim starts a turn on \texttt{AgentTask} to reserve quota and project paired prompt IDs from \texttt{ContextSpace}, and then \textbf{(2)}~streams LLM chunks through \texttt{AgentTask} to verify non-truncated completion.
For each proposed tool call, \textbf{(3)}~\sys validates schemas, paths, and pinned \texttt{ExtensionDomain} hooks to issue a single-use \texttt{ActionCap},
which \textbf{(4)}~the host shim redeems right before OS execution
if the epoch and argument bytes match, and \textbf{(5)}~\sys commits the paired batch (or \texttt{Ctrl-C} cancellation markers) atomically into \texttt{ContextSpace}.

\subsection{Rationale: Per-Session Serialization}
\label{sec:ov-rationale}

Routing a session's transitions through one synchronous kernel instance resembles a per-session ``Big Kernel Lock'' (BKL)~\cite{10.1145/2797022.2797042},
raising a natural question: \emph{why serialize control transitions per session rather than using fine-grained locks?}
\sys deliberately pairs a \emph{serialized per-session control plane} inside the kernel with a \emph{concurrent I/O effect plane} in harness services for three reasons.
First, \emph{deadlock-free cross-subsystem atomicity}: transitions routinely span multiple abstractions (e.g., settling a tool call checks the live task epoch, retires the \texttt{ActionCap}, updates \texttt{AgentTask} quotas, and commits a paired \texttt{ContextSpace} entry),
so running each call synchronously to completion eliminates cross-lock deadlocks and intra-kernel time-of-check-to-time-of-use windows.
Second, \emph{control-versus-effect separation}: by Amdahl's law, external I/O (LLM streams, OS subprocesses, and plugin cleanups) takes $10\text{ ms}$ to over $10\text{ s}$, whereas a composite multi-call turn control path inside \sys takes ${\sim}12.7\,\mu\text{s}$ ($<0.13\%$),
leaving concurrent tools and streams to run in parallel in the runtime's event loop.
Third, \emph{proof tractability and lock-free multi-session scaling}:
per-session serialization reduces kernel proofs to sequential state-machine refinement in Verus
rather than concurrent separation logic~\cite{10.1016/j.tcs.2006.12.034},
while multi-session servers scale horizontally without lock contention by creating independent per-session Wasm instances
(\S\ref{sec:eval-perf}).

Crucially, per-call atomicity inside the kernel does \emph{not} make an external multi-call turn atomic:
between calls, OS subprocesses, disk writes, and plugin disposers
run asynchronously and can fail, hang, or race with interrupts,
motivating epoch fencing and physical crash/file guards (\S\ref{sec:kernel}) composed with explicit host-shim safety rules (\S\ref{sec:verif}).

\section{\sys Design}
\label{sec:kernel}

This section details how \sys's kernel mechanisms resolve Challenges~1--3 (\S\ref{sec:intro}).

\subsection{Interface and Hook Continuations}
\label{sec:kern-p1}
\label{sec:ov-iface}

\begin{figure}[!t]
\centering
\includegraphics[width=\columnwidth]{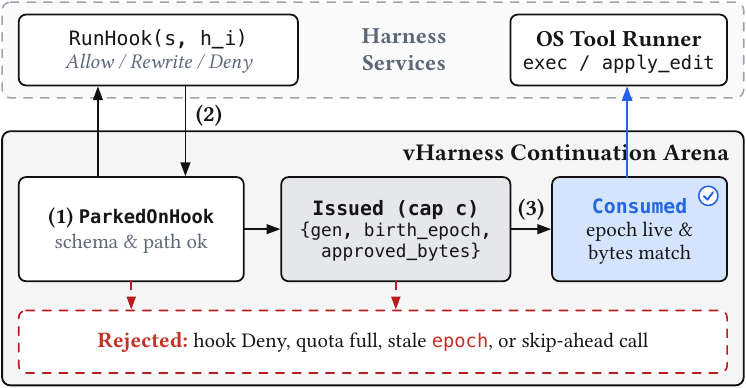}
\vspace{-0.8em}
\caption{\textbf{Staged hook continuations in \sys.} \emph{Each pending tool call steps through a private arena continuation slot across asynchronous plugin hooks (\textbf{1}--\textbf{2}) before issuing and redeeming a single-use, epoch-bound \textup{\texttt{ActionCap}} (\textbf{3}).}}
\vspace{-0.6em}
\label{fig:chokepoint-slot}
\end{figure}

Because \sys cannot block on external I/O, a multi-step operation
must split across separate kernel calls driven by unverified harness services (Challenge~1).
\sys secures these split workflows without exposing internal state through four mechanisms
and a set of carefully designed interfaces (interface details in the appendix).

\myparagraph{Descriptor-Based State Isolation.}
Passing raw object references or mutable structs across the kernel boundary would let buggy or delayed callbacks tamper with internal fields or replay expired permissions.
Inspired by OS file descriptors~\cite{Singularity,10.1145/3593856.3595914}, \sys stores all \texttt{AgentTask}, \texttt{ContextSpace}, \texttt{ActionCap}, and \texttt{ExtensionDomain} instances inside private indexed tables (\emph{arenas}) and exposes only integer \emph{descriptors} packing a slot index, object kind, and an 8-bit generation counter (\texttt{gen}).
Whenever a slot is freed or consumed, \sys increments its \texttt{gen} and permanently retires the slot at $255$ recycles,
immediately rejecting stale or forged descriptors without counter wrap-around.
It can support tens of thousands of tool allocations per session, and is easy to support $32$- or $64$-bit \texttt{gen} under the same proof.

\myparagraph{Request--Action Calls and Host-Shim Interposition.}
Calling JavaScript directly from inside the kernel or suspending mid-call would invite reentrant state races and break sequential verification.
\sys instead follows a synchronous \emph{request--action} model~\cite{multikernel}: harness services perform external I/O asynchronously and invoke \sys as events complete, while each kernel call runs atomically to completion and returns an explicit action describing the next external step.
To prevent unverified services from bypassing mediation, the host shim (\S\ref{sec:ov-arch}) interposes at four external choke points~\cite{251572,280866}: starting an LLM turn (\texttt{begin\_turn}), launching an OS tool or file edit (\texttt{claim\_cap}), flushing durable journal records, and staging plugin hot-reloads (\texttt{stage\_reload}).

\myparagraph{Staged Hook Continuations.}
Before an OS tool executes, third-party plugin hooks in harness services may asynchronously inspect, rewrite, or block its arguments across multiple \texttt{await} points.
To track a pending tool call across these separate kernel calls without trusting harness services, \sys allocates a private \emph{continuation slot} in its arena that advances through three states (Figure~\ref{fig:chokepoint-slot}).
\textbf{(1)}~When the LLM proposes a tool call (\texttt{begin\_admit}), \sys checks that the response stream ended cleanly and satisfies schema and path rules, parks a continuation slot \texttt{s} in \texttt{ParkedOnHook}, and returns \texttt{RunHook(s, h\_i)} instructing harness services to run the first hook.
\textbf{(2)}~As each hook finishes (\texttt{settle\_hook}), \sys steps slot \texttt{s} across \texttt{Allow} or argument-rewriting (\texttt{Rewrite}) results until all hooks pass, then reserves task quota and transitions the slot to \texttt{Issued} by returning a single-use \texttt{ActionCap} \texttt{c} bound to its slot generation (\texttt{gen}), the task's current \texttt{birth\_epoch}, and the final \texttt{approved\_bytes}.
\textbf{(3)}~Right before invoking the OS tool runner, the host shim must redeem \texttt{c} (\texttt{claim\_cap}), which marks \texttt{c} \texttt{Consumed} only if the task epoch is still live and the outgoing argument bytes match \texttt{approved\_bytes}.
Cases like hook denials or stale epochs that try to skip hooks are rejected.

\begin{figure*}[!t]
\centering
\includegraphics[width=0.98\textwidth]{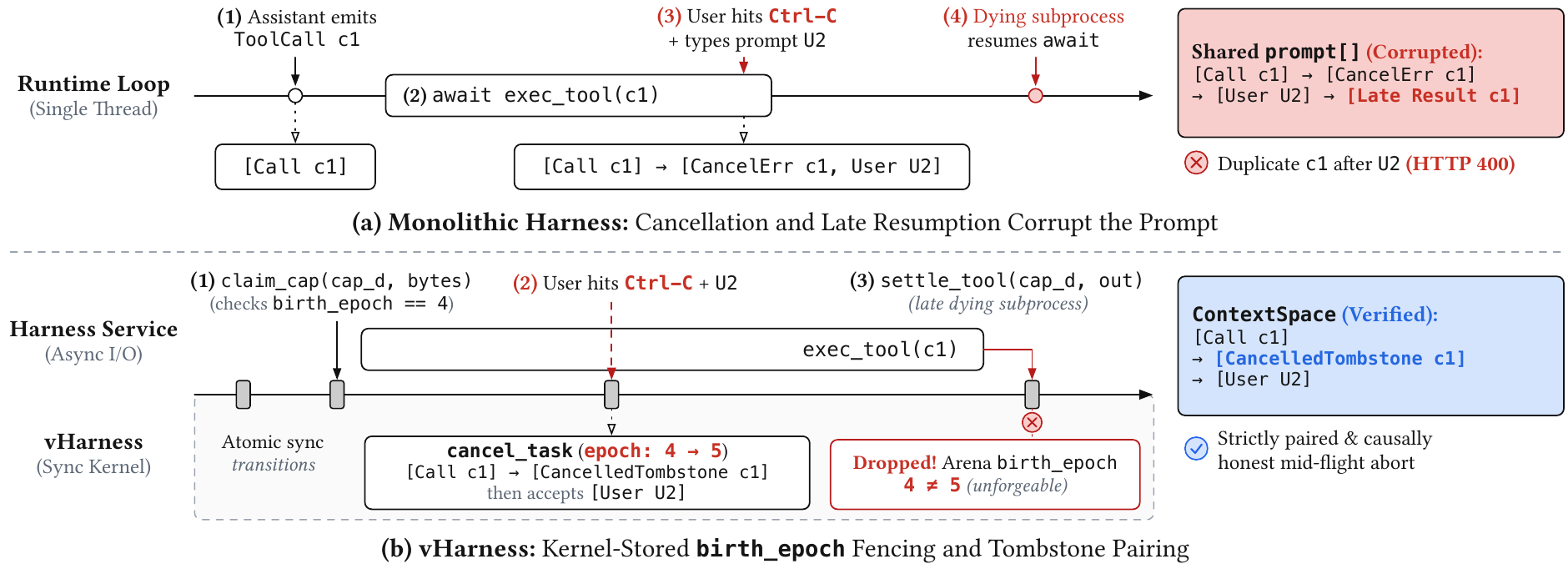}
\vspace{-0.3em}
\caption{\textbf{Interrupt handling under mid-execution cancellation.} \emph{(a)~In a monolithic harness, a dying subprocess resumes after \textup{\texttt{Ctrl-C}} and appends \textup{\texttt{[Late Result c1]}} past \textup{\texttt{[User U2]}} (\textup{\texttt{HTTP 400}}). (b)~\sys advances the task's \textup{\texttt{epoch}} ($4 \rightarrow 5$) on cancellation to pair \textup{\texttt{[CancelledTombstone c1]}} (\textbf{2}), dropping the late subprocess callback (\textbf{3}) via kernel-stored \textup{\texttt{birth\_epoch}}.}}
\vspace{-0.3em}
\label{fig:interrupt-fencing}
\end{figure*}

\myparagraph{Lightweight Validation of Boundary Payloads.}
Copying megabyte transcripts, nested JSON schemas, and fuzzy file-edit searches into the kernel on every call would inflate marshaling and proof overhead, whereas leaving validation to harness services risks state corruption.
\sys separates untrusted preparation in services from validation in private kernel memory across three paths:
(1)~services keep raw message text locally and pass integer message IDs into \texttt{ContextSpace}, so prompt projection and compaction (\texttt{compact\_span}) verify call--result pairing without copying text;
(2)~services compile tool JSON schemas once at registration into flat lookup tables checked in one linear pass during admission; and
(3)~for file patches (\texttt{apply\_edit}), services locate candidate byte offsets $[s, e)$ heuristically while kernel verifies exact span matching and splices replacements on a private in-kernel file buffer, leaving surrounding bytes untouched.
Keeping metadata, schema tables, and patched buffers inside kernel memory eliminates shared-buffer TOCTTOU~\cite{251572,10179357}.
To write a verified edit safely to disk, the host shim stages the patched buffer to a same-directory temporary file with \texttt{fdatasync} and re-verifies target \texttt{(inode, SHA-256)} right before an atomic \texttt{rename},
eliminating torn writes and catching concurrent modifications
(rule \textbf{D3}, \S\ref{sec:verif-trust}).

\subsection{Asynchronous Interrupt Handling}
\label{sec:kern-p2}

When an interrupt (e.g., \texttt{Ctrl-C}, mid-turn steering, or a crash) arrives mid-turn, running OS subprocesses cannot be rolled back or killed instantaneously (Challenge~2).
\sys separates \emph{immediate logical revocation} inside the kernel from \emph{asynchronous physical cleanup} in harness services.

\myparagraph{Epoch Fencing for Task and Subagent Aborts.}
Deleting an interrupted tool call on \texttt{Ctrl-C} hides file side effects already performed by a running subprocess,
whereas leaving the call open lets the exiting subprocess resume later and append a stale result past the user's next prompt (Figure~\ref{fig:interrupt-fencing}a).
To fence late callbacks without waiting on subprocess exit, each \texttt{AgentTask} maintains a monotonically increasing integer \emph{epoch} counter tracking its live generation, and every issued \texttt{ActionCap} records its creation epoch (\texttt{birth\_epoch}) in private kernel memory.
Suppose tool call \texttt{c1} launches under $\texttt{epoch} = 4$ after redeeming its capability (\textbf{(1)} in Figure~\ref{fig:interrupt-fencing}b).
When the user presses \texttt{Ctrl-C} and submits prompt \texttt{User U2} (\textbf{(2)}), the host shim invokes \sys's task-cancellation interface (\texttt{cancel\_task}), which increments the task's \texttt{epoch} ($4 \rightarrow 5$) in $O(1)$ time (propagating transitively to any child subagents or scripted workers), discards partial streamed tool blocks, and pairs unsettled calls in \texttt{ContextSpace} with explicit cancellation markers (\texttt{CancelledTombstone c1}) while keeping settled results from the batch.
Because \texttt{ContextSpace} is immediately paired, \texttt{User U2} is admitted right away; when the dying subprocess later exits and reports its output via the tool-completion interface (\texttt{settle\_tool}, \textbf{(3)}), \sys sees $\texttt{birth\_epoch}\ (4) < \texttt{epoch}\ (5)$ and drops it as a no-op.

\myparagraph{Batch-Gated Mid-Turn Steering.}
Mid-turn \emph{steering} messages redirect the next LLM turn without aborting running tools, yet appending them immediately splits active calls from their pending results.
\sys instead buffers incoming steering prompts in a private FIFO staging queue (\texttt{queue\_steer}) without advancing the task's \texttt{epoch}, flushing them atomically into \texttt{ContextSpace} only after every call in the active batch settles.

\myparagraph{Commit-Gated Journaling and Crash Recovery.}
Flushing disk state on every streamed token stalls output, whereas appending unframed log lines asynchronously risks unpaired tool batches or half-written records on crash.
\sys uses a \emph{commit-gated write-ahead journal} that buffers streamed tokens in memory and flushes length- and checksum-framed records to disk only before irreversible transitions: issuing an \texttt{ActionCap}, reserving child quota, committing a compaction, or advancing an epoch (rule \textbf{D2}, \S\ref{sec:verif-trust}).
On restart after a crash, all volatile in-memory \texttt{ActionCap} handles vanish; recovery truncates any partially written tail record to the last intact synced entry and replays the log (\texttt{recover\_journal}), preserving the persisted \texttt{session\_id} while advancing any open task \texttt{epoch} before accepting new work so interrupted calls pair cleanly with cancellation markers and pre-crash grants can never replay.

\subsection{Customizing Agent Harnesses}
\label{sec:kern-p3}

Real harnesses enforce different local \emph{turn rules} and \emph{plugin lifecycles}, yet implementing them in unverified services would re-expose critical state to races (Challenge~3).
\sys captures local turn rules via \emph{verified policy modes} in common \sys and isolates structural plugin models inside harness-specific \texttt{ExtensionDomain} modules.

\myparagraph{Policy Modes.}
Harnesses apply different local choices over shared state: on mid-stream \texttt{Ctrl-C}, Pi drops partial drafts whereas DSH retains streamed text stripped of incomplete tool blocks; after a hook rewrites arguments, DSH re-runs schema checks whereas Pi accepts the rewrite directly.
Common \sys encodes these options
as statically typed policy flags under one shared proof and still enforces safety properties (\autoref{sec:verif}).

\myparagraph{Specialized Plugin with \texttt{ExtensionDomain}.}
Because plugin architectures differ structurally,
common \sys pins a consistent \texttt{ExtensionDomain} snapshot across each active turn while each harness-specific kernel verifies its own lifecycle transitions (\S\ref{sec:impl}).
For Pi's flat extensions, \veripi stages \texttt{/reload} swaps in a versioned hook table applied on the next turn.
For DSH's peer-plugin graph, \veridsh maintains an acyclic dependency graph and prepares hot-reloads (\texttt{stage\_reload}) in a separate shadow table without disturbing active turns.
When retiring a plugin, \veridsh delays final disposal until active dependents finish and cleanup handlers complete in reverse registration order (\texttt{ack\_cleanup}), and allows re-enabling a disabled plugin (\texttt{enable\_domain}) under a new generation only after its prior generation has fully drained.

\section{Verifying Async Safety in \sys}
\label{sec:verif}

\begin{figure}[!t]
  \centering
  \includegraphics[width=\columnwidth]{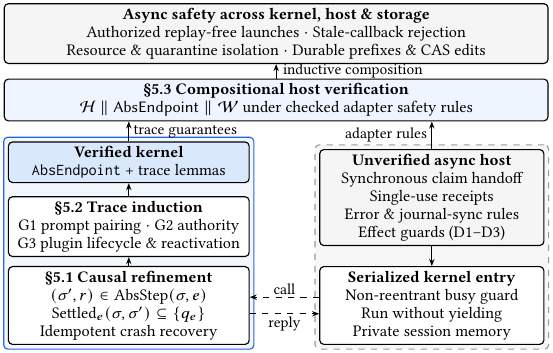}
  \vspace{-1.1em}
  \caption{\textbf{Three-layer verification across the kernel--host boundary.} \emph{Dashed arrows show synchronous calls and replies; upward arrows combine verified kernel trace guarantees with checked adapter safety rules.}}
  \vspace{-0.9em}
  \label{fig:verification-three-layers}
\end{figure}

We use Verus~\cite{verus,cortenmm,anvil,verismo,reffs} to verify \sys's kernel calls (\S\ref{sec:kernel}) across asynchronous events between them. If \texttt{Ctrl-C} arrives while a tool call awaits a hook, can the returning callback corrupt a later turn, and when may the host act on a kernel reply? Figure~\ref{fig:verification-three-layers} answers both across three proof layers:
(1)~under serialized, non-yielding kernel entry over private Wasm memory, callbacks interleave only between calls, letting \emph{interrupt-safe causal refinement} (\S\ref{sec:verif-model}) verify each call and crash recovery in \veripi and \veridsh;
(2)~\emph{trace induction} (\S\ref{sec:verif-traces}) lifts per-call invariants across arbitrary call sequences so revoked authority stays revoked however late a callback arrives; and
(3)~\emph{compositional host verification} (\S\ref{sec:verif-e2e}) composes \veridsh{} with the host shim and OS/storage effects under checked adapter rules.

\begin{definition}[Async Safety]
\label{def:async-safety}
A session kernel is \emph{async-safe} if and only if all three properties below hold on every finite trace of kernel calls, for every ordering of asynchronous events between calls:
\begin{itemize}[leftmargin=3mm, nosep, topsep=2pt]
\item \textbf{G1 (Causal Prompt Integrity):} In every settled prompt span projected from \texttt{ContextSpace}, each tool call pairs uniquely with its result or cancellation marker, with no orphaned settlements.
\item \textbf{G2 (Mediated Tool Execution):} Every redeemed \texttt{ActionCap} consumes live authority bound to the approved post-hook argument bytes, conserves task and session quotas, and confines file edits to validated byte spans.
\item \textbf{G3 (Quiescent Plugin Lifecycles):} Active plugins in \texttt{ExtensionDomain} form an acyclic graph over live providers, exclusive leases have unique owners, and disposal waits until dependents stop and reverse-order cleanups finish.
\end{itemize}
\end{definition}

\vspace{1.5pt}\noindent
Definition~\ref{def:async-safety} specifies safety (ruling out Figure~\ref{fig:motiv-failures}'s failure classes), while bidirectional (\texttt{<==>}) postconditions ensure valid requests make forward progress rather than trivially rejecting inputs (\S\ref{sec:verif-model}).

\subsection{Interrupt-Safe Causal Refinement}
\label{sec:verif-model}
\label{sec:verif-invariants}

\myparagraph{The Turn-vs.-Call Granularity Dilemma.}
Deductive verifiers check individual non-blocking calls, yet agent safety spans multi-call turns.
Unlike storage syscalls that complete in one step or roll back on crash~\cite{fscq,yggdrasil,reffs}, a turn spans separate kernel calls (\texttt{begin\_admit}, \texttt{settle\_hook}, \texttt{claim\_cap}, \texttt{settle\_tool}) across external I/O: modeling a turn as one atomic step hides mid-turn interrupts, yet applying \textbf{G1} to raw history after each call would reject any tool call still awaiting its result.
Nor can an interrupted turn roll back or wait: if parallel call $c_1$ has modified a file while $c_2$ still runs on \texttt{Ctrl-C}, rolling back hides $c_1$'s side effects while waiting stalls the user on $c_2$.

\myparagraph{Partitioning Committed and In-Flight State.}
\sys verifies one step per call over an abstract state $\sigma = \alpha(k)$ separating cross-turn state from mid-turn work:
{\small\setlength{\abovedisplayskip}{4.5pt}\setlength{\belowdisplayskip}{4.5pt}
\begin{equation}
\sigma = \langle S_{\text{com}}, \; S_{\text{inflight}}, \; E \rangle
\label{eq:abs-state}
\end{equation}
}Here, $S_{\text{com}}$ holds settled prompt spans, settled quotas, and active plugin graphs; $S_{\text{inflight}}$ holds parked continuations, open tool batches, capabilities, and staged reloads; and $E$ maps each task to its current epoch, tagging scheduled work with its admission \emph{origin} $o = (\text{session}, \text{epoch}, \text{turn})$.
Staging calls mutate only $S_{\text{inflight}}$ (while open siblings stay in flight), batch settlement commits a paired span atomically into $S_{\text{com}}$, and cancellation advances $E$ to commit settled results ($c_1$) alongside cancellation markers for open calls ($c_2$).

\myparagraph{Causal Refinement and Crash Recovery.}
Write $\operatorname{step}(k, e) = (k', r)$ when the concrete endpoint processes request $e$ into state $k'$ and reply $r$, and let $\operatorname{AbsStep}(\sigma, e)$ specify the allowed abstract outcomes (without wildcard catch-all arms, so failed calls never drop state silently).
Beyond forward simulation~\cite{lynch-vaandrager-untimed}, our refinement enforces \emph{causal slot isolation} across concurrent tools and \emph{idempotent prefix recovery} across crashes:

\begin{definition}[Interrupt-Safe Causal Refinement]
\label{def:causal-refinement}
A concrete state $k$ is valid if its arena representation is well formed and $\sigma = \alpha(k)$ satisfies $\mathcal{I}(\sigma)$. Endpoint $C$ \emph{causally refines} $A$ via $\alpha$ if initial states are valid and, for every $\operatorname{step}(k, e) = (k', r)$ from valid $k$ ($\sigma' = \alpha(k')$) and journal prefix $J'$:
\begin{enumerate}[leftmargin=*, nosep, topsep=2pt]
\item \emph{Step Simulation:} $k'$ is valid and $(\sigma', r) \in \operatorname{AbsStep}(\sigma, e)$.
\item \emph{Causal Result Binding:} Suppose $e$ delivers a result for ticket $q_e = (o_e, c_e)$ (origin $o_e$, call slot $c_e$) with issuing task $t_e$. Let $o(\sigma,t_e)$ denote its current origin and $\operatorname{Settled}_e(\sigma, \sigma')$ denote the slots settled by $e$:
\[
\operatorname{Settled}_e(\sigma, \sigma') \subseteq \{q_e\} \,\land\, \big(o_e \ne o(\sigma,t_e) \Rightarrow \sigma' = \sigma \land r \in R_{\text{err}}\big)
\]
\item \emph{Idempotent Recovery:} Replaying $J'$ yields valid $k_r = \operatorname{recover}(J')$ preserving committed history, fencing open checkpoints and budget holds, with $\alpha(\operatorname{recover}(\operatorname{journal}(k_r))) = \alpha(k_r)$.
\end{enumerate}
\end{definition}

\vspace{1.5pt}\noindent
In Condition~(2), retiring a ticket's arena generation on use prevents duplicate settlement even within a live origin, and the same task-origin guard $o(\sigma, t_e)$ covers hook continuations (\texttt{settle\_hook}) and child tasks.
In Condition~(3), $\operatorname{recover}(J')$ deterministically replays the longest intact checksummed prefix $J'$, fencing unfinished batches with cancellation markers and clearing $S_{\text{inflight}}$~\cite{yggdrasil}.

\myparagraph{Illustrative Example.}
Suppose Turn~$3$ of task $t$ (session $s$, epoch $E(t)=4$) launches parallel calls $c_1, c_2$, staging tickets $q_1=(o_4, c_1)$ and $q_2=(o_4, c_2)$ with $o_4=(s, 4, 3)$ in $S_{\text{inflight}}$.
First, when $c_1$ finishes (\texttt{settle\_tool} on $q_1$), Condition~(1) stages $c_1$'s result in $S_{\text{inflight}}$ (keeping $S_{\text{com}}$ paired), while Condition~(2) bounds $\operatorname{Settled}_e(\sigma,\sigma') \subseteq \{q_1\}$ so $c_2$ stays open.
Second, if \texttt{Ctrl-C} arrives (\texttt{cancel\_task}), Condition~(1) advances $E(t)$ to $5$ and commits $[c_1 \mapsto \text{result},\; c_2 \mapsto \text{cancelled}]$ into $S_{\text{com}}$, preserving \textbf{G1}.
Third, when $c_2$'s exiting process later calls \texttt{settle\_tool} with stale $q_2$, Condition~(2) sees $o_4 \ne o(\sigma,t)$ and rejects it ($\sigma' = \sigma$).
Finally, on crash, Condition~(3) replays $J'$ to advance $E(t)$ and fence $c_2$ idempotently.

\subsection{Trace Induction}
\label{sec:verif-traces}

Definition~\ref{def:causal-refinement} checks a returning callback only at its arrival step, yet a hook or subprocess spawned at step $i$ under $o_e = o(\sigma_i, t_e)$ may return at step $j \gg i$ after arbitrary turns, cancellations, reloads, or crashes.
To rule out intervening steps recycling an origin or slot, we lift single-step refinement by induction over finite request--reply traces (continuing from $\alpha(k_r)$ after recovery), proving trace inclusion between concrete endpoint $C$ and specification $A$:
{\small\setlength{\abovedisplayskip}{4.5pt}\setlength{\belowdisplayskip}{4.5pt}
\begin{equation}
  \mathrm{Tr}_{\mathrm{fin}}(C) \;\subseteq\; \mathrm{Tr}_{\mathrm{fin}}(A)
  \label{eq:trace}
\end{equation}
}\myparagraph{Permanent Invalidation of Delayed Callbacks.}
Along any trace, induction relates concrete state $k_j$ when a delayed callback $e$ arrives at step $j$ to $\sigma_j = \alpha(k_j)$.
Cancelling a task, advancing a turn, or replaying a crash journal increases task epochs or turn numbers monotonically, while recycled arena slots increment their generation counters and retire permanently at maximum generation.
Consequently, once any cancellation, turn boundary, or crash supersedes $o_e$ between steps $i$ and $j$, $o_e \ne o(\sigma_j,t_e)$ holds at every future step $j$, forcing step $j$ to reject $e$ with $\sigma_{j+1} = \sigma_j$ even if a later turn reuses the same slot.

\myparagraph{Trace-Wide Async Safety (\textbf{G1--G3}).}
Together with single-step simulation, trace induction establishes Definition~\ref{def:async-safety} across arbitrary call sequences.
For \textbf{G1}, committed history grows as an append-only prefix ($S_{\text{com}}$ at step $i$ stays intact at all $j \ge i$), published spans are bidirectionally paired, and rejected callbacks leave prompt views unchanged.
For \textbf{G2}, a capability never regains authority once redeemed or epoch-fenced, sequential admission mutual exclusion holds per individual admission handshake/slot,
and settled plus reserved usage across all five quota dimensions (turns, tokens, cost, calls, and children) respects session and epoch limits.
For \textbf{G3}, active plugin graphs stay acyclic, an exclusive lease transfers to a new generation only after an explicit release or disposal seal, and teardown terminates because each drain step strictly reduces remaining active dependents and pending cleanups; to ensure these guards do not vacuously wedge plugins, Verus proves $3$- and $4$-step reactivation traces returning \texttt{Pending} and \texttt{Disposed} plugins to \texttt{Active}.

\subsection{Compositional Host Verification}
\label{sec:verif-e2e}
\label{sec:verif-trust}
\label{sec:verif-opt}

Kernel trace proofs ensure \sys authorizes only valid actions, yet the unverified TypeScript host shim is what physically \emph{executes} OS tools, plugin disposers, and disk writes.
If the shim yielded at \texttt{await} after redeeming an \texttt{ActionCap} and before spawning the OS subprocess, an arriving \texttt{Ctrl-C} would advance the kernel epoch while the resuming shim still launched the revoked tool; similarly, a buggy shim could replay a granted reply twice.
To verify this handoff without modeling $545\text{K}$ TypeScript SLOC, we compose \veridsh's abstract endpoint with the host shim $\mathcal{H}$ and OS world $\mathcal{W}$:
{\small\setlength{\abovedisplayskip}{4.5pt}\setlength{\belowdisplayskip}{4.5pt}
\begin{equation}
  \Sigma_{\mathrm{sys}} \;=\; \mathcal{H} \;\parallel\; \mathsf{AbsEndpoint} \;\parallel\; \mathcal{W}
  \label{eq:e2e-world}
\end{equation}
}Here, $\mathcal{H}$ tracks suspended event-loop tasks, cached task origins, and single-use \emph{receipt seals} (host tokens recording whether a kernel grant has already been consumed), while $\mathcal{W}$ records launched OS tools, live and quarantined resources, durable journal frames, and versioned files.
Because JavaScript runs each event-loop turn single-threadedly between \texttt{await} points, invoking \texttt{claim\_cap} and spawning the OS tool without an intervening \texttt{await} executes as one atomic joint transition that redeems the capability in $\mathsf{AbsEndpoint}$, consumes its receipt seal in $\mathcal{H}$, and logs the launch in $\mathcal{W}$.

\myparagraph{Adapter Rules and Properties of the Composed Model.}
Composition narrows the host shim's responsibility to $\vhHostRules$ local adapter safety rules across four roles:
(1)~\emph{serialized kernel entry}, using Wasm borrow traps, a host \texttt{busy} flag, non-yielding dispatchers, and private Wasm memory so callbacks interleave only between calls;
(2)~\emph{synchronous handoff}, starting tool execution or disposers immediately after a claim without yielding, rechecking cancellation after prior suspension, and consuming each receipt seal at most once;
(3)~\emph{fail-closed error and sync propagation}, aborting on nonzero kernel error codes, refreshing cached origins on epoch advances, and flushing journal frames to disk before reporting durability; and
(4)~\emph{physical effect-plane guards}, enforcing disposer timeout quarantine (\textbf{D1}), length- and checksum-framed journal recovery (\textbf{D2}), and conditional CAS file rename (\textbf{D3}, \S\ref{sec:kernel}).
For every trace of $\Sigma_{\mathrm{sys}}$ satisfying these rules, Verus proves four end-to-end properties over $\mathcal{W}$:
(i)~every recorded OS launch consumes live kernel authority and a fresh receipt seal, with consumed seals retained across modeled crashes to prevent post-crash replay;
(ii)~stale callbacks never mutate committed prompt history or $\mathcal{W}$'s launch log;
(iii)~unquarantined resource bindings match live kernel leases while timed-out keys stay quarantined; and
(iv)~durable journal prefixes replay deterministically on crash while conditional edits advance files atomically.

\myparagraph{Proof-Scaling Co-Design and TCB.}
Co-designing \sys's data representations with its specifications keeps SMT verification in Z3 fast and modular (\S\ref{sec:eval-verif}).
Integer-indexed arena records in $S_{\text{inflight}}$ replace higher-order callback closures with first-order state, while flat pre-compiled schema tables and byte-slice validators~\cite{10.1145/238721.238781,FormalBPFJit,yggdrasil} avoid recursive ASTs and string quantifiers.
Across module boundaries, \texttt{closed spec fn} visibility firewalls~\cite{3026877.3026928,verus,anvil,cortenmm} encapsulate graph reachability, quota sums, and wire codecs behind quantifier-free lemmas so solver context stays compact.
Inside Wasm, Verus proves absence of arithmetic overflow and out-of-bounds panics with zero admitted axioms,
while static analysis, fault injection, and differential fuzzing check the shim's adapter rules (\S\ref{sec:impl}).
Our TCB includes Verus/Z3, the Rust-to-Wasm compiler, scalar ABI wrappers, and the checked host/OS boundary.

\section{Implementations and Case Studies}
\label{sec:impl}
\label{sec:impl-wasm}
\label{sec:impl-assurance}

We implement \sys, \veripi (for Pi \texttt{v1.4.0}~\cite{PiAgent}), and \veridsh (for DeepSeek Harness \texttt{v0.2.2-rc.1}~\cite{deepseek-harness2026}) in Rust and Verus~\cite{verus} ($\vhExecSloc$ verified executable SLOC, reusing $\vhVeripiReuse$ and $\vhVeridshReuse$ of verified code in \veripi and \veridsh).
Each verified kernel compiles to an in-process Wasm~\cite{10.1145/3062341.3062363} module instantiated once per session over a narrow scalar byte-buffer ABI ($\vhTrustedSloc$ trusted SLOC) that shares no pointers~\cite{251572,10179357} and enforces non-reentrancy directly inside Wasm via \texttt{RefCell::try\_borrow\_mut} traps.
The TypeScript host shims total $\vhHostShimSloc$ unique SLOC (${\sim}\vhHostShimShare$ of combined host SLOC; $7.3\text{K}$ in \veripi and $11.4\text{K}$ in \veridsh, including $1.3\text{K}$ shared helpers): the vast majority consists of routine upstream class/interface adapters, wire serialization, and compatibility plumbing, whereas safety-critical handoffs concentrate at the four narrow choke points (\texttt{begin\_turn}, \texttt{claim\_cap}, journal flush, and \texttt{stage\_reload}, \S\ref{sec:kern-p1}).

\myparagraph{Our Usage of AI and Lessons Learned.}
We manually designed and implemented \sys, its invariants and specifications, using AI only for coding, proof hints, and prose polishing under line-by-line review.
Our lesson is that AI fails at end-to-end verification: LLMs draft local proofs well, yet often weaken postconditions just to pass checks.
We take full responsibility for all code, proofs, results, and text.

\subsection{Case Study 1: \veripi}
\label{sec:impl-veripi}

\veripi integrates into Pi ($159\text{K}$ SLOC; \S\ref{sec:bg-arch}) via a thin host shim ($4.6\%$ of Pi SLOC) to run \emph{unmodified Pi extensions, UIs, and built-in tools} with provable async safety.
Pi's centralized turn loop, tool checks, and flat \texttt{/reload} hooks map directly onto \texttt{AgentTask}, \texttt{ActionCap}, and versioned \texttt{ExtensionDomain} tables (\S\ref{sec:kern-p3}), leaving one Pi-specific behavior to mediate:

\myparagraph{Tree-Structured Conversation Branches and Compaction.}
Pi stores each session as a tree of conversation branches and lets users switch branches while prior-branch tools are still running; without isolation, finishing old-branch tools append stale results onto the new branch, and pre-\texttt{fsync} compaction crashes leave dangling summary IDs.
\veripi couples each \texttt{ContextSpace} branch switch with an \texttt{AgentTask} epoch increment to drop late old-branch callbacks, and flushes compaction summaries synchronously before exposing their IDs.

\subsection{Case Study 2: \veridsh (DeepSeek Harness)}
\label{sec:impl-veridsh}

\veridsh integrates into DeepSeek Harness ($386\text{K}$ SLOC; \S\ref{sec:bg-arch}) via a thin host shim ($3.0\%$ of DSH SLOC) to run \emph{unmodified DSH plugins, UIs, and tool runners} atop DSH's decentralized Cordis~\cite{shi2026programmingparadigmspatiotemporalcomposability} runtime with end-to-end async safety.
Crucially, our Verus proofs over \sys and \veridsh cover \emph{all} lifecycle, dependency, and effect-disposal specifications formalized in Cordis's pen-and-paper calculus~\cite{shi2026programmingparadigmspatiotemporalcomposability}, while discharging its unverified assumptions (e.g., assumed acyclicity and heap isolation) and extending guarantees to prompt pairing, mediated tools, and crash recovery.
Each independent DSH runtime instance owns one Cordis container paired with one dedicated \texttt{ExtensionDomain} kernel instance, which mediates plugin lifecycles and hot-reloads across all fibers and nested workers within that runtime:

\myparagraph{Decoupling Plugin Graphs from Reflective Proxies.}
In DSH, every subsystem is a peer plugin accessing other plugins via reflective JavaScript \texttt{Proxy} objects while mutating dependencies and cleanups on the shared heap (\S\ref{sec:bug-classes}).
\veridsh keeps this \texttt{Proxy} syntax in the host shim so plugins need zero code changes, while isolating the dependency graph inside \texttt{ExtensionDomain} (\S\ref{sec:kern-p3}) to enforce cycle rejection, deterministic activation, and reverse-order cleanup draining.

\myparagraph{Hook-Pipeline Snapshots and Lease-Safe Hot-Reload.}
DSH chains plugins into sequential (\emph{waterfall}) hook pipelines where mid-pipeline hot-reloads can skip active handlers or strand exclusive resource leases on failure.
\veridsh pins an immutable handler snapshot at pipeline start, stages replacements in \texttt{ExtensionDomain}'s shadow table, and reclaims or quarantines (\textbf{D1}) retiring leases on disposal seal so failed reloads roll back cleanly.

\myparagraph{Hierarchical Tasks for Scripted Multi-Tool Workers.}
DSH's scripted workers (\emph{Programmatic Tool Calling}) let local code invoke multiple tools in a loop within one turn, risking runaway calls after \texttt{Ctrl-C}.
\veridsh models each worker as a child \texttt{AgentTask} sharing its parent's quota tree and requiring an \texttt{ActionCap} per nested call, so parent cancellation or quota exhaustion transitively revokes child capabilities and drops late worker events.

\newcommand{\evalJournalCommitMs}{12.40\text{ ms}}
\newcommand{\evalJournalDeltaSec}{12.64\text{ s}}
\newcommand{\evalJournalSpeedup}{1{,}019\times}
\newcommand{\evalWfVeridshZero}{553.2\text{ ms}}
\newcommand{\evalWfDshZero}{537.8\text{ ms}}
\newcommand{\evalWfVeridshNodeDelta}{+15.4\text{ ms}}
\newcommand{\evalWfVeripiNodeDelta}{+41.8\text{ ms}}
\newcommand{\evalWfVeripiNodeSpan}{73.5 \rightarrow 115.4\text{ ms}}
\newcommand{\evalWfVeripiBunDelta}{+169.3\text{ ms}}
\newcommand{\evalWfVeripiBunSpan}{57.1 \rightarrow 226.4\text{ ms}}
\newcommand{\evalWfVeridshNodeOvhHalf}{+0.64\%}
\newcommand{\evalWfVeridshNodeOvhFull}{+0.23\%}
\newcommand{\evalWfVeripiNodeOvhHalf}{+0.84\%}
\newcommand{\evalWfVeripiNodeOvhFull}{+0.30\%}
\newcommand{\evalWfVeripiBunOvhHalf}{+1.65\%}
\newcommand{\evalWfVeripiBunOvhFull}{+0.55\%}

\begin{figure*}[!t]
\centering
\captionsetup[subfigure]{labelformat=parens, labelfont={bf,footnotesize}, textfont={bf,footnotesize}, skip=2.5pt}
\includegraphics[width=3.20in]{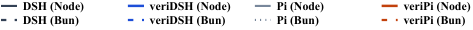}\\[2pt]
\begin{subfigure}[b]{2.15in}
\centering
\includegraphics[width=2.15in]{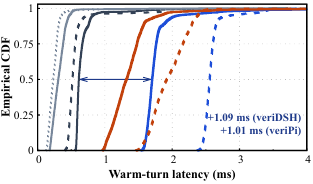}
\caption{Warm-turn CDF ($1{,}960$ turns)}
\label{fig:eval-session-cdf}
\end{subfigure}\hfill
\begin{subfigure}[b]{2.14in}
\centering
\includegraphics[width=2.14in]{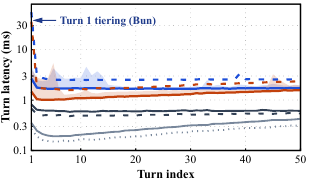}
\caption{$50$-turn latency scaling}
\label{fig:eval-session-scaling}
\end{subfigure}\hfill
\begin{subfigure}[b]{2.48in}
\centering
\includegraphics[width=2.48in]{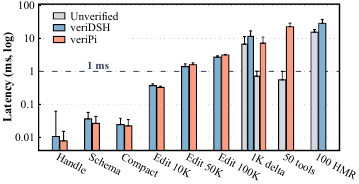}
\caption{Kernel \& stress primitives}
\label{fig:eval-session-prims}
\end{subfigure}
\vspace{-0.5em}
\caption{\textbf{Session lifecycle and kernel primitive latency.} \emph{(a)~Warm-turn CDF (turns $2$--$50$); (b)~per-turn latency across $50$ turns with growing history; (c)~Node.js kernel and stress primitives (\textup{\texttt{p50}} bars, \textup{\texttt{p95}} whiskers).}}
\vspace{-0.4em}
\label{fig:eval-session}
\end{figure*}

\section{Evaluation}
\label{sec:eval}

\myparagraph{Experimental Setup.}
We evaluate \veridsh and \veripi against unmodified DeepSeek Harness \texttt{0.2.2-rc.1} (DSH)~\cite{deepseek-harness2026} and Pi \texttt{1.4.0}~\cite{PiAgent} on a Linux x86-64 server (Intel Xeon Platinum 8468V, $8$ pinned cores, \texttt{ext4} on LVM) running Node.js 24.11.0, Bun 1.4.4, Verus \texttt{0.2026.08.23}, Z3 4.16.0, and Rust 1.97.1.
Performance benchmarks discard $5$ warm-up runs and report median (\texttt{p50}) and tail (\texttt{p95}) latencies across $40$ measured runs ($45$ paired trials in ablations).

\subsection{Verification Effort}
\label{sec:eval-verif}

Verifying all $\vhExecSloc$ executable Rust lines requires $\vhKernelSpecProofSloc$ lines of single-step specifications and proofs
($\vhSpecProofRatio$ spec-and-proof-to-code ratio)
plus $\vhEteTotalSloc$ lines for trace and host-composition theorems.
Verus discharges $\vhVerifChecks$ proof checks in $\vhAllVerifTime$: $\vhRuntimeChecks$ across the eight runtime crates ($\vhRuntimePostcondCov$ public functions with explicit postconditions plus $\vhInternalChecks$ internal helpers and proof lemmas) and $\vhEteChecks$ trace and host-composition checks in our end-to-end proof crate ($\vhEteTheorems$ named theorems; $\vhPostcondCov$ public postconditions total).
Static host-shim checking across all $\vhHostShimFiles$ shim files takes $\vhHostAnalyzerMs$.

\subsection{Microbenchmarks}
\label{sec:eval-perf}

\begin{figure*}[!t]
\centering
\captionsetup[subfigure]{labelformat=parens, labelfont={bf,footnotesize}, textfont={bf,footnotesize}, skip=2.5pt}
\begin{subfigure}[b]{1.67in}
\centering
\includegraphics[width=1.67in]{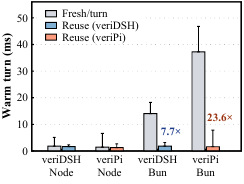}
\caption{Instance reuse}
\label{fig:eval-ablate-reuse}
\end{subfigure}\hfill
\begin{subfigure}[b]{1.72in}
\centering
\includegraphics[width=1.72in]{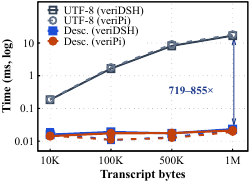}
\caption{Descriptor indexing}
\label{fig:eval-ablate-desc}
\end{subfigure}\hfill
\begin{subfigure}[b]{1.71in}
\centering
\includegraphics[width=1.71in]{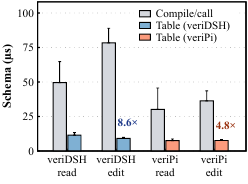}
\caption{Pre-compiled schemas}
\label{fig:eval-ablate-schema}
\end{subfigure}\hfill
\begin{subfigure}[b]{1.37in}
\centering
\includegraphics[width=1.37in]{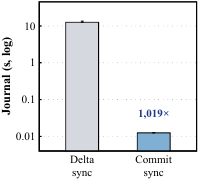}
\caption{Commit-gated sync}
\label{fig:eval-ablate-journal}
\end{subfigure}
\vspace{-0.5em}
\caption{\textbf{Boundary optimization ablations (\S\ref{sec:kernel}, \S\ref{sec:impl}).} \emph{(a)~Session-pinned Wasm reuse vs.\ per-turn instantiation; (b)~descriptor indexing vs.\ UTF-8 transfer (solid: Node.js, dashed: Bun); (c)~compiled schema tables vs.\ per-call compilation; (d)~commit-gated vs.\ per-chunk \textup{\texttt{fsync}} ($1{,}000$ chunks, \textup{\texttt{ext4}}).}}
\vspace{-1.15em}
\label{fig:eval-ablations}
\end{figure*}

\myparagraph{Session Latency and Multi-Session Scaling.}
Crossing a Wasm boundary on every state transition could add turn latency or degrade as history grows, so we run $50$-turn sessions with growing transcripts on Node.js and Bun (Figure~\ref{fig:eval-session}a,b).
Across $1{,}960$ warm turns (turns~$2$--$50$, Figure~\ref{fig:eval-session}a), \veripi and \veridsh add $+1.01\text{ ms}$ and $+1.09\text{ ms}$ of median control latency on Node.js ($+1.69\text{ ms}$ and $+2.04\text{ ms}$ on Bun), keeping Node.js turn-control latency at $1.3$--$1.7\text{ ms}$.
Wasm compilation and JIT tiering occur once at Turn~1 ($1.5$--$2.7\text{ ms}$ on Node.js and $36$--$55\text{ ms}$ on Bun, Figure~\ref{fig:eval-session}b), after which session-pinned reuse keeps latency flat through Turn~50 regardless of history length.
A single session adds $17$--$36\text{ MiB}$ of peak RSS, while extra sessions sharing one compiled \texttt{WebAssembly.Module} (\S\ref{sec:ov-rationale}) add ${\sim}70\text{ KiB}$ of RSS (${\sim}51\,\mu\text{s}$ initialization) and scale lock-free to $6.14\text{M ops/s}$ ($4.96\times$) on $8$ workers.

\myparagraph{Kernel Primitives and Stress Workloads.}
Interactive turns often trigger bursts of streamed tokens, parallel tools, or plugin updates, so we benchmark individual primitives alongside stress bursts on Node.js (Figure~\ref{fig:eval-session}c).
Routine primitives (capability lookup, schema and path checks, and $5{,}000$-message compaction) finish in $8$--$36\,\mu\text{s}$, while verified file patching (\texttt{apply\_edit}) scales linearly from $0.33$--$0.37\text{ ms}$ at $10\text{ KiB}$ to $2.7$--$3.1\text{ ms}$ at $100\text{ KiB}$.
Even bursty stress workloads streaming $1{,}000$ token chunks, mediating $50$ concurrent tools in \veripi ($0.45\text{ ms}$/tool), or hot-reloading $100$ plugins in \veridsh finish under $29\text{ ms}$, avoiding turn bottlenecks.

\myparagraph{Boundary Optimization Ablations.}
To explain why isolated Wasm mediation stays fast, we disable each optimization from \S\ref{sec:kernel} across paired trials (Figure~\ref{fig:eval-ablations}).
First, reusing a session-pinned Wasm instance rather than instantiating per turn speeds up warm turns by $7.7\times$--$23.6\times$ on Bun and cuts Node.js \texttt{p95} latency by over $2\times$ (Figure~\ref{fig:eval-ablations}a).
Second, passing integer message descriptors instead of full UTF-8 transcripts keeps turn admission and compaction at $19$--$23\,\mu\text{s}$ on $1\text{ MiB}$ histories ($719$--$855\times$ speedup, Figure~\ref{fig:eval-ablations}b).
Third, pre-compiling JSON schemas at registration speeds up per-call validation by $4.0\times$--$8.6\times$ (Figure~\ref{fig:eval-ablations}c).
Finally, coalescing \texttt{ext4} journal flushes to once per commit rather than syncing each of $1{,}000$ chunks cuts durable write time from \evalJournalDeltaSec{} to \evalJournalCommitMs{} ($\evalJournalSpeedup$, Figure~\ref{fig:eval-ablations}d).

\subsection{End-to-End Multi-Tool Workflow}
\label{sec:eval-workflow}

\begin{figure}[!t]
\centering
\captionsetup[subfigure]{labelformat=parens, labelfont={bf,footnotesize}, textfont={bf,footnotesize}, skip=2.5pt}
\begin{subfigure}[b]{1.51in}
\centering
\includegraphics[width=1.51in]{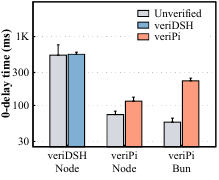}
\caption{$0$-delay session}
\label{fig:eval-workflow-local}
\end{subfigure}\hfill
\begin{subfigure}[b]{1.60in}
\centering
\includegraphics[width=1.60in]{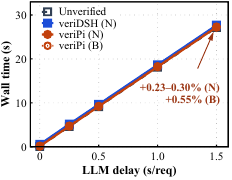}
\caption{Wall time vs.\ LLM delay}
\label{fig:eval-workflow-pacing}
\end{subfigure}
\vspace{-0.5em}
\caption{\textbf{End-to-end $10$-turn multi-tool workflow.} \emph{(a)~Zero-delay latency (\textup{\texttt{p50}}/\textup{\texttt{p95}}); (b)~wall time across $0$--$1.5\text{ s}$ LLM delays.}}
\vspace{-1.0em}
\label{fig:eval-workflow}
\end{figure}

To measure end-to-end impact when kernel mediation interleaves with file I/O, tool execution, and LLM streaming, Figure~\ref{fig:eval-workflow} evaluates a $10$-turn workflow ($18$ LLM requests) over a $50\text{ KiB}$ file combining $8$ search, edit, and write calls with hooks, Turn~6 \texttt{Ctrl-C} cancellation and steering, and Turn~9 compaction.\footnote{Both DSH and \veridsh hit an upstream Bun 1.4.4 \texttt{ripgrep} subprocess hang on this fixture, so DSH workflow runs use Node.js.}
Under default non-\texttt{fsync} session logging at $0\text{ ms}$ LLM delay (Figure~\ref{fig:eval-workflow}a), \veridsh and \veripi add only \evalWfVeridshNodeDelta{} ($\evalWfDshZero \rightarrow \evalWfVeridshZero$) and \evalWfVeripiNodeDelta{} ($\evalWfVeripiNodeSpan$) across all $10$ turns on Node.js (\evalWfVeripiBunDelta{} on Bun from scalar Wasm copies on the $50\text{ KiB}$ edit).
Under realistic $0.5$--$1.5\text{ s}$ per-request LLM response delays (Figure~\ref{fig:eval-workflow}b), verified and unverified wall-clock curves are nearly indistinguishable, adding $\evalWfVeridshNodeOvhHalf$--$\evalWfVeripiNodeOvhHalf$ at $0.5\text{ s}$/request and $\evalWfVeridshNodeOvhFull$--$\evalWfVeripiNodeOvhFull$ at $1.5\text{ s}$/request on Node.js ($\evalWfVeripiBunOvhFull$ on Bun).
Enabling optional crash-safe disk journaling adds $0.99$--$1.20\text{ s}$ over the $10$ turns on our \texttt{ext4}/LVM volume (combining host journal writes and commit-gated \texttt{fdatasync} flushes), trading ${\sim}100\text{ ms}$/turn for guaranteed crash recovery that default non-\texttt{fsync} logging lacks.

\subsection{Compatibility and Failure Prevention}
\label{sec:eval-correctness}

\myparagraph{Drop-In Compatibility.}
Without modifying a single test assertion, \veridsh and \veripi pass $100\%$ of the original DSH and Pi test suites ($17{,}719$ unmodified tests covering turn loops, tools, SDKs, HMR rollback, and crash recovery), confirming drop-in ecosystem compatibility.

\myparagraph{Failure Prevention.}
To verify that formal guarantees translate into concrete defect elimination, we evaluate $63$ executable failure-reproduction scenarios spanning \textbf{G1} (prompt pairing, branch forks, and crash replay), \textbf{G2} (capabilities, schemas, path containment, file edits, and nested quotas), and \textbf{G3} (plugin dependencies, LIFO cleanups, leases, and failed HMR): \veridsh and \veripi block all $63$ failures, while our static analyzer and fault-injection suite catch all injected host-shim and \textbf{D1--D3} violations (\S\ref{sec:verif-trust}).
Analysis of all $846$ historical stateful bug fixes from \S\ref{sec:bug-classes} further shows that \veripi and \veridsh structurally prevent $52.0\%$ of all stateful bugs ($55.9\%$ of async-triggered stateful bugs), with the remainder involving legacy log-format migrations and external OS subprocess quirks outside the kernel boundary.

\section{Related Work and Discussion}
\label{sec:related}

\myparagraph{Formally Verified Systems.}
Verified OS kernels, distributed systems, and subsystems~\cite{sel4,3026877.3026928,10.1145/2815400.2815428,FormalBPFJit,verus,cortenmm,anvil,verismo,fscq,yggdrasil,reffs}
have explored methods for tractable verification about many good properties.
To our knowledge, \sys is the first system to bring microkernel-style isolation and Verus refinement to interactive agent harnesses via interrupt-safe causal refinement across asynchronous events.

\myparagraph{Isolation and Extensibility.}
Prior systems isolate untrusted extensions inside a host via safe languages, software fault isolation, or bytecode verifiers~\cite{SPINOS,Singularity,TockOS,bento,enoki,VINO,10.1145/238721.238781,254384,280866,251572,10179357,KrakenGuard,kflex,kfuse}, yet statically verifying arbitrary extensions hits expressiveness and soundness limits~\cite{10.1145/3593856.3595892,BPFVerifSanitized,eBPFVerifierStateEmbedding}.
Cordis's pen-and-paper plugin calculus~\cite{shi2026programmingparadigmspatiotemporalcomposability} assumes acyclic graphs externally without shared-heap isolation.
\sys inverts this boundary by isolating and formally verifying the compact harness kernel, dynamically rejecting plugin cycles and unifying \texttt{ExtensionDomain} with task epochs, prompt pairing, and \texttt{ActionCap} mediation.

\myparagraph{Agent Systems.}
Agents~\cite{yao2023reactsynergizingreasoningacting} have spurred developer harnesses and evaluation platforms~\cite{3737916.3739517,Wang2024OpenHandsAO,chen2025aiopslabholisticframeworkevaluate,PiAgent,deepseek-harness2026} alongside LLM scheduling and context runtimes such as AIOS~\cite{mei2025aios} and MemGPT~\cite{packer2024memgptllmsoperatingsystems}, yet all keep control state on unverified harnesses.
\sys can complement process sandboxes~\cite{runc,Namespaces7LinuxManual,ControlGroupsLinux,gvisor,firecracker,dong2026deltaboxmillisecondscalesandboxcheckpoint,wu2026crabsemanticsawarecheckpointrestoreruntime}
by formally verifying the harness.

\myparagraph{Discussion and Future Work.}
Claude~\cite{claudecode,claudeweb} and Codex~\cite{codex} can use \sys as the core due to the similar architecture.
In the future, we will support more harness systems and incorporate techniques like capability-restricted JS runtimes and copy-on-write snapshots~\cite{10.1145/3830418.3843858} to enhance \sys.

\section{Conclusion}
\label{sec:concl}
\label{sec:conclusion}

We present \sys, a microkernel-inspired system that re-architects monolithic agent harnesses by decoupling fast-evolving harness services from a formally verified harness kernel to guarantee \emph{async safety}.
Our experience building \veridsh and \veripi
confirms its generality, compatibility, and efficiency across distinct harness architectures.

\bibliographystyle{plain}
\bibliography{ref}

\end{document}